\documentclass[aps,prl,groupedaddress,superscriptaddress,amsmath,amssymb,twocolumn,nofootinbib]{revtex4-2}

\usepackage{graphicx}
\usepackage{dcolumn}
\usepackage{bm}
\usepackage{hyperref}

\begin{document}


\title{Symmetry breaking and chirality rectification in period-tripled nonlinear oscillators}

\author{Yingming Yan}
\affiliation{Department of Physics, the Hong Kong University of Science and Technology, Clear Water Bay, Kowloon, Hong Kong, China}
\affiliation{William Mong Institute of Nano Science and Technology, the Hong Kong University of Science and Technology, Clear Water Bay, Kowloon, Hong Kong, China}
\author{Tze Ue Ngai}
\affiliation{Department of Physics, the Hong Kong University of Science and Technology, Clear Water Bay, Kowloon, Hong Kong, China}
\affiliation{William Mong Institute of Nano Science and Technology, the Hong Kong University of Science and Technology, Clear Water Bay, Kowloon, Hong Kong, China}
\author{C. Han}
\affiliation{Department of Physics, the Hong Kong University of Science and Technology, Clear Water Bay, Kowloon, Hong Kong, China}
\affiliation{William Mong Institute of Nano Science and Technology, the Hong Kong University of Science and Technology, Clear Water Bay, Kowloon, Hong Kong, China}
\author{H. B. Chan}
\email{hochan@ust.hk}
\affiliation{Department of Physics, the Hong Kong University of Science and Technology, Clear Water Bay, Kowloon, Hong Kong, China}
\affiliation{William Mong Institute of Nano Science and Technology, the Hong Kong University of Science and Technology, Clear Water Bay, Kowloon, Hong Kong, China}
\affiliation{IAS Center for Quantum Matter, the Hong Kong University of Science and Technology, Clear Water Bay, Kowloon, Hong Kong, China}

\date{\today}

\begin{abstract}
We experimentally demonstrate controllable breaking of the three-fold symmetry of a period-tripled electromechanical resonator by adding a phase-coherent drive at the vibration frequency. The system exhibits both local saddle-node annihilations and global bifurcations that trigger topological restructuring of the basins of attraction. Continuous phase sweeps induce sequential loss and recovery of stability of the states. Crucially, interstate transitions exhibit chirality rectification: robust unidirectional switching independent of the rotation direction of the symmetry breaking perturbation.
\end{abstract}

\maketitle


\textit{Introduction --} Bifurcations play an important role in nonlinear oscillators\cite{Guckenheimer1983}. At a bifurcation point, the behavior of a system changes drastically in response to small changes of system parameters. The vast majority of experiments on nonlinear resonators so far involve local bifurcations where the stability of a fixed point changes, accompanied by the merging of two or more states. For example, the sharp change of oscillation amplitude in the saddle-node bifurcations in Duffing oscillators and the pitchfork bifurcations in parametric oscillators have been used to detect small changes in system parameters, in systems ranging from mechanical resonators\cite{Aldridge2005,Stambaugh2006,Defoort2015} to Josephson circuits\cite{Siddiqi2004}. Alternatively, the emergence of multiple coexisting stable states can be used in memory or logic applications\cite{Mahboob2008,Frimmer2019}. In Hopf bifurcations, the creation of limit cycles near a fixed point results in self-sustained oscillations\cite{Sun2016,Ochs2022} that can be used in precision time-keeping or measurements of the eigenfrequency of the modes. 

While much progress has been made in understanding and exploiting local bifurcations in nonlinear resonators, few experiments have explored the topological changes in the phase space that occur far from the vicinity of fixed points. Such global bifurcations may involve orbits merging with each other or fixed points colliding with orbits\cite{Guckenheimer1983}. Unlike local bifurcations, analysis of global bifurcations cannot be done by the generic method of linearizing the equations of motion about a fixed point. Furthermore, the topological changes in global bifurcations in general do not involve changes in the stability of fixed points. As a result, the resonator stays in the same attractor adiabatically when the system parameters are swept, with no sharp changes of the resonator response. To reveal the global topological changes in experiments, it is therefore necessary to perturb the resonator away from an attractor and record the subsequent trajectory as the system evolves with time. Recent studies considered the trajectories of a resonator under resonant and parametric drives, and classified different regions in phase space according to the nature of the flow\cite{Villa2025}.

In this letter, we parametrically modulate the asymmetry of the confinement potential of an electromechanical resonator at frequency $\omega_p$ near three times its eigenfrequency $\omega_0$.\ An appropriate initial perturbation is required to excite the system out of the stable zero-amplitude state into one of three coexisting vibration states that are period-tripled with respect to the parametric modulation. We measure the basins of attraction and show that they exhibit a three-fold ($\mathbb{Z}_3$) symmetry. A resonant drive at $\omega_p/3$ with amplitude $F_{d}$ and phase $\phi_{d}$ is then added to break the three-fold symmetry. As $F_{d}$ is increased, some of the basins eventually shrink to zero in a local bifurcation where a stable state annihilates with a saddle point. We demonstrate that, in addition to the anticipated local bifurcations, global bifurcations also arise in period-tripled oscillators, leading to non-trivial topological restructuring of the basins. Such changes can only be observed by perturbing the resonator away from a stable state. If $\phi_{d}$ is slowly swept at a sufficiently strong $F_{d}$, each period-tripled state in turn disappears and re-emerges, leading to sequential interstate switching. At the onset of interstate switching, we find that the chirality of the sweeping of $\phi_{d}$ is rectified in the interstate switching: Regardless of the sweep direction of $\phi_{d}$, interstate switching among the period-tripled states always occur in the same sequence. 

\begin{figure}
\includegraphics[scale=0.365]{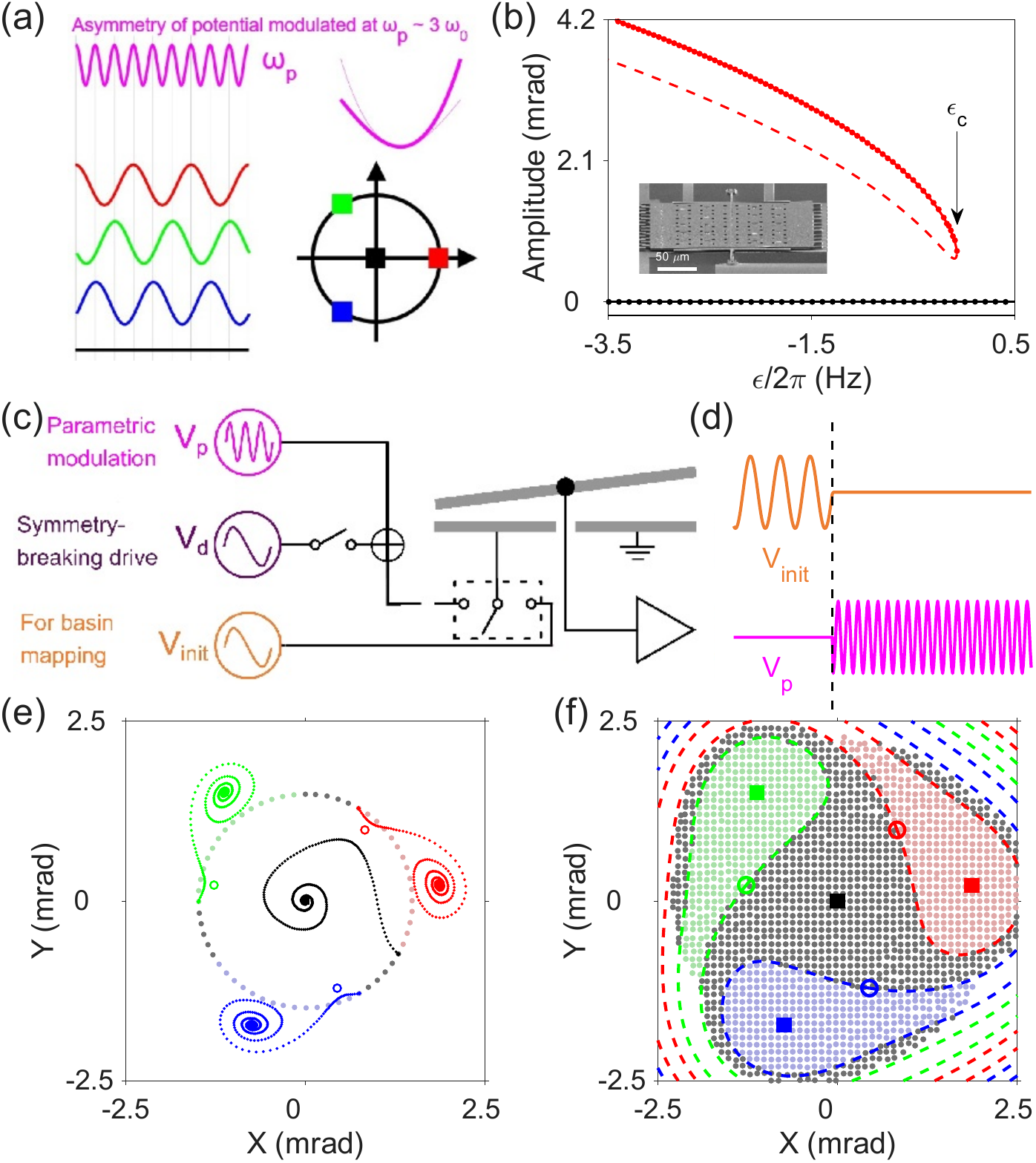}

\caption{(a) Modulation of the asymmetry of the confinement potential (purple) at frequency ${\omega}_{p}$ near three times the eigenfrequency ${\omega}_{0}$ generates three coexisting vibrational states (red, blue and green) with period tripled that of the modulation, offset in phase by $2\pi/3$. The zero-amplitude state (black) is also stable. (b) Measured vibration amplitude (circles) as a function of frequency detuning $\epsilon$ of the drive. Solid and dashed lines represent stable and unstable states (saddle points) respectively obtained from theory. A saddle-node bifurcation occurs at ${\epsilon}_{c}$. Inset: Scanning electron micrograph of the torsional oscillator. (c) Excitation and detection scheme. (d) Periodic voltage $V_{\text{init}}\cos\left[(\frac{{\omega}_{p}}{3})t+{\phi}_{\text{init}}\right]$ is applied to generate a resonant drive to set the initial location in XY phase space. At time marked by the dash line, the resonant drive is replaced by the parametric modulation associated with $V_{p}\cos({\omega}_{p}t)$. (e) For fixed $V_{\text{init}}$, the initial states for different ${\phi}_{\text{init}}$ lie on a circle in the XY space (large dots). For the transient response, only four trajectories are shown (small dots). The initial state and the trajectories are plotted with colors that indicate the final state into which the resonator settles. (f) Measured stable states are shown as solid squares. The saddle points (hollow circles) and separatrices (dashed lines) are calculated with Eq.~\eqref{eq:D1}. Measurements of the basins are shown as the small solid circles. Each solid circle denotes the location of an initial state and the color indicates the final state into which the resonator eventually settles.}

\label{fig:Fig1} 
\end{figure}

\textit{Period-tripled oscillations--} We excite period-tripled oscillations in the fundamental vibrational mode of an electromechanical torsional resonator. The simplest equation that captures the main features of period-tripled oscillations takes the following form:
\begin{equation}
    \label{eq:motion}
     \ddot{\theta }+{\omega }_{0}^{2}\theta +2\Gamma \dot{\theta }+\gamma {\theta }^{3}=F_{\mathrm{p}}{\theta }^{2}\cos{\left({\omega }_{p}t\right)}	
\end{equation}
where the eigenfrequency $\omega_{0}/2\pi$ is $\sim$ 15660 Hz, the damping constant $\Gamma/2\pi$ is 0.19 Hz and $\gamma = -4.09\times {10}^{-7}\ \text{kg m}^2 \text{s}^{-2}$ denotes the Duffing nonlinearity. 
$F_{p}$ is the strength of the parametric modulation at frequency $\omega_{p}$ close to $3\omega_{0}$ that is proportional to the amplitude $V_{p}$ of ac voltage $V_{p}\cos({\omega }_{p}t)$ applied to a nearby electrode. The modulation term contains ${\theta}^{2}$, corresponding to the cubic term in the confinement potential. In other words, the asymmetry in the potential is modulated at $\sim~{3\omega}_{0}$ [Fig.~\ref{fig:Fig1}(a)], in contrast to ordinary parametric oscillators where the width of the potential is modulated at $\sim{2\omega }_{0}$. Vibrations of the plate are detected by measuring the charge flowing out of the top plate, using a lockin amplifier referenced to ${\omega}_{p}/3$. Figure ~\ref{fig:Fig1}(b) shows the measured vibration amplitude as a function of frequency detuning $\varepsilon =\frac{{\omega }_{p}}{3}-\ {\omega }_{o}$. There are three coexisting stable vibration states at ${\omega}_{p}/3$ with identical amplitude and phase difference of $2\pi/3$ [Fig.~\ref{fig:Fig1}(a)]. 
Notably, the zero-amplitude state is stable for all ${\omega }_{p}$, unlike period-doubled parametric oscillators where there is a range of modulation frequencies where the zero-amplitude state is unstable
\cite{Arndt2022,Tadokoro2020}. 

The lockin amplifier measures the two quadratures X and Y of the vibration amplitude at frequency $\omega_{p}/3$, with $\theta =\operatorname{\ X\ cos}{[\left({\omega }_{p}/3\right)t]}-\operatorname{\ Y\ }{sin[\left({\omega }_{p}/3\right)t]}$. Figure~\ref{fig:Fig1}(f) shows the XY space where the measured zero-amplitude state is plotted as a solid black square and the three measured period-tripled states are plotted as red, blue and green solid squares respectively. The hollow circles represent the three saddle points from theory. Each saddle point lies on a separatrix that separates the basins of attraction of two stable states. The basins of attraction exhibit three-fold rotational symmetry.

Achieving stable period-tripled vibrations requires an appropriate initial perturbation to excite the resonator out of the zero-amplitude state to reach the isolated branch. As shown in Fig.~\ref{fig:Fig1}(d), initially the modulation of the confinement potential asymmetry at ${\omega}_{p}$ is turned off by setting $V_{p} = 0$, while a resonant drive $V_{\text{init}}\cos\left[(\frac{{\omega}_{p}}{3})t+{\phi}_{\text{init}}\right]$
is turned on. By adjusting ${\phi}_{\text{init}}$, the initial state can be chosen to lie on any point on a circle in Fig.~\ref{fig:Fig1}(e). The radius of the circle is controlled by $V_{\text{init}}$. At time indicated by the dashed line in Fig.~1(d), the resonant drive at ${\omega}_{p}/3$ is turned off and the parametric modulation at ${\omega}_{p}$ is turned back on. Depending on ${\phi}_{\text{init}}$, the resonator settles into any one of the three period-tripled states or the zero-amplitude state. For each destination state, we pick one representative initial state and plot the corresponding transient response in Fig.~\ref{fig:Fig1}(e). Other initial states are plotted with a color that denotes to which destination state the system eventually settles. Notably, to excite a specific period-tripled state, it is necessary to choose both $V_{\text{init}}$ and ${\phi }_{\text{init}}$ properly. The resonator must be perturbed to an initial state that lies within the basin of attraction of the period-tripled state. 

By varying both $V_{\text{init}}$ and ${\phi}_{\text{init}}$ over a wide range of values, the basin of attractions can be directly measured. The procedure is similar to that for a Duffing oscillator in Ref.~\cite{Kozinsky2007}. In Fig.~\ref{fig:Fig1}(f), each small solid circle represents one initial location in the XY phase space and the color of the circle indicates the final state into which the resonator settles. Solid circles of different colors are separated by separatrices calculated based on Eq.~\eqref{eq:D1}, indicating good agreement between measurement and theory. Figure~\ref{fig:Fig1}(f) displays three-fold symmetry. Each stable period-tripled state is enclosed by the corresponding separatrix. On the other hand, the zero-amplitude state is surrounded by all three separatrices. 

\textit{Measurement of topological restructuring of basins in global bifurcations--} Next, we apply a weak secondary drive $F_{d}\cos(\frac{{\omega }_{p}}{3}t+{\phi }_{d})$ simultaneously with the parametric modulation ${F_{p}\theta }^{2}\cos({\omega }_{p}t)$ and study the breaking of three-fold symmetry in the rotating frame. $F_{d}$ is proportional to the amplitude $V_{d}$ of the ac voltage applied [Fig.~\ref{fig:Fig1}(c)]. Intuitively, the phase ${\phi}_{d}$ of a weak secondary drive can be chosen to make one of the period-tripled states more favourable than the other two. The basin of attraction of this period-tripled state expands while the basins of the other two period-tripled states shrink. Despite losing the three-fold symmetry, for small $F_{d}$ the basins remain topologically identical to that of $F_{d} = 0$. 

In the limit of large $F_{d}$, the effects of the resonant drive dominate the parametric modulation. The system behaves as a Duffing oscillator with either one or two stable states. Therefore, if $F_{d}$ is increased from zero at fixed ${\phi}_{d}$, one expects the occurrence of local bifurcations where two of the three period-tripled states annihilate with the corresponding saddle points. One of our major findings is that aside from the anticipated local bifurcations, period-tripled oscillators also undergo global bifurcations with nontrivial topological restructuring of the basins. 
The threshold value of $F_{d}$ for the occurrence of global bifurcations turns out to be lower than that for local bifurcations. Figure 2 shows a typical example for $V_{d}$ fixed at 40 $\mu$V and different values of ${\phi}_{d}$. In Fig.~2(a), the topology is identical to that for $V_{d} = 0$ [Fig.~1(f)], even though the blue basin has expanded while the green basin has shrunk.

\begin{figure}
\includegraphics[scale=0.325]{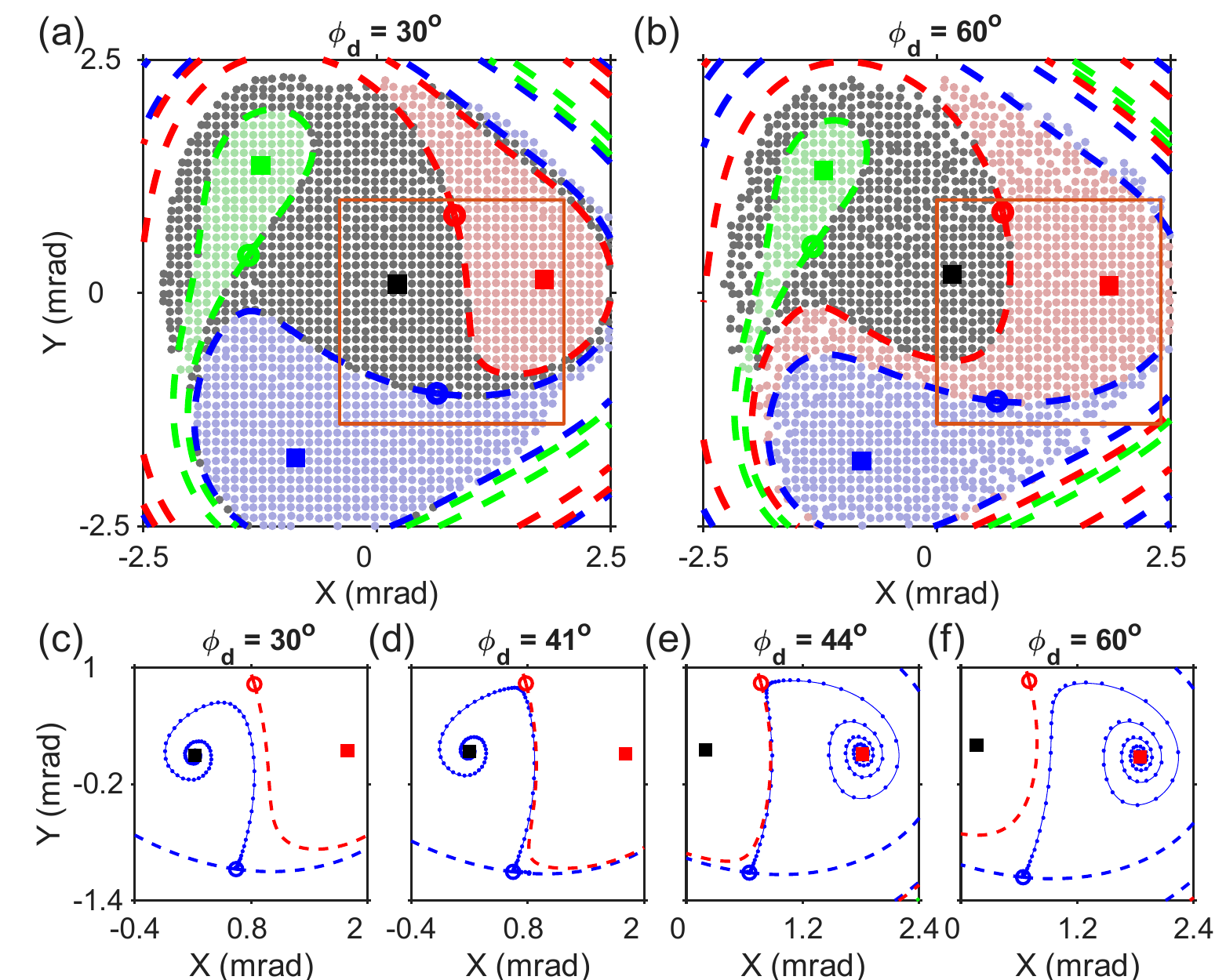}

\caption{(a) At ${\phi }_{d} = {30}^{0}$ and $V_{d}$ = 40 $\mu$V, the topology of the basins is identical to Fig.~1(f) with no symmetry-break drive. The basins for period-tripled states are isolated from each other by the black basin. Each separatrix surrounds a period-tripled state. (b) A different topology at ${\phi }_{d} = {60}^{0}$. The red basin encloses the blue basin. The red basin is surrounded by two separatrices (red and blue) instead of only the red one. Measurements are shown as small circles. (c) A close-up of the region enclosed by the brown rectangle in (a) at ${\phi}_{d} = {30}^{0}$. The red dashed line is a stable manifold of the red saddle, forming part of the red separatrix.  It approaches the blue saddle and bends right. The thin blue line is an unstable manifold for the blue saddle. It approaches the red saddle, bends left and spirals into the black state. Measurements are shown as blue dots. (d) The topology remains the same for ${\phi}_{d} = {41}^{0}$. The red dashed line moves closer to the thin blue line between the two saddles. (e) The topology has changed for ${\phi}_{d} = {44}^{0}$.\ The red dashed line has now moved to the right-hand side of the thin blue line. The former bends left. The latter bends right and spirals to the red stable state. (f) At ${\phi}_{d} = {60}^{0}$, the red dashed line moves away from the thin blue line between the two saddles. The topological restructuring happens between (d) and (e), in a global bifurcation where a heteroclinic trajectory runs from the blue saddle to the red saddle.}

\label{fig:Fig2} 
\end{figure}

Figure 2(b) shows the basins after a global bifurcation has taken place. The red basin has taken on an entirely different shape. It is not possible to deform the red basin in Fig.~2(a) and arrive at Fig.~2(b). A number of topological changes have taken place while the number of stable states remains unchanged. First, the red basin has topologically deformed so that it encloses the blue basin. The blue basin is now surrounded by the red basin rather than the black one. Second, the boundaries of the red basin are formed by both the red and blue separatrices, instead of the red separatrix alone. 
Third, the boundary of the black basin comprises of only the green and red separatrices, but not the blue one. This topological change of the basins is directly measured in experiment [the small solid circles in Figs.~2(a) and 2(b)]. 

The topological restructuring of the basins takes place via a saddle-saddle connection\cite{Guckenheimer1983}. Figures 2(c), 2(d), 2(e) and 2(f) illustrate the saddle-saddle connection by zooming into the phase space enclosed by the brown boxes in Figs.~2(a) and 2(b) for a range of ${\phi}_{d}$ close to the bifurcation value. In Fig.~2(c), an unstable manifold of the blue saddle point (solid blue line) and a stable manifold of the red saddle (dashed red line that forms part of the red separatrix) approach each other. The former then spirals into the black state on the left-hand side while the latter moves away to the right-hand side. As ${\phi}_{d}$ is increased [Fig.~2(d)], the solid blue and dashed red curves move even closer to each other in the region between the two saddle points. At the global bifurcation point, a saddle-saddle connection occurs: The unstable manifold of the blue saddle and the stable manifold of the red saddle merge together to become a single heteroclinic trajectory that joins the blue saddle to the red saddle. Upon further increase of ${\phi}_{d}$ past the global bifurcation point, the red separatrix undergoes a topological change. It moves away from the unstable manifold of the blue state to the left-hand side [Fig.~2(e)], thereby leading to the enclosure of the blue basin by the red basin. 

The topological restructuring of the red basin changes the destination state if the initial state is close to the blue saddle. In Figs.~2(c) and 2(d), the system starts near the blue saddle and relaxes to the black state as shown by the blue solid line that represents the unstable manifold of the blue saddle. In Fig.~2(e) and 2(f), if the system starts from the same location, it relaxes to the red state instead. 

\textit{Chirality rectification for sequential switching in local bifurcations--} When $V_{d}$ is further increased to exceed another threshold value, the basin of a period-tripled state shrinks to zero and disappears near a specific ${\phi}_{d}$ in a local bifurcation. 
Similar local bifurcations occur for the other two period-tripled states at ${\phi}_{d}+ {120}^{0}$ and ${\phi}_{d}+ {240}^{0}$ respectively. In Figs.~3(a) and 3(d) where $V_{d}$ = 69.6 $\mu$V, the green basin is surrounded by the red basin. The green period-tripled state and the green saddle are close to each other. 
As ${\phi}_{d}$ is increased, a local bifurcation takes place, where the green period-tripled state and the green saddle merge in a local bifurcation and the green basin disappears [Figs.~3(b) and 3(e)]. 
Upon further increase of ${\phi}_{d}$, the green basin re-emerges, as shown in Figs.~3(c) and 3(f). The disappearance and re-emergence of the green state is directly measured in our experiment, with good agreement with theory. Figure 3(g) illustrates the range of ${\phi}_{d}$ at which the three period-tripled states exist. 
There are small gaps for the blue, red and green lines at ${\phi}_{d} \sim {-170}^{0}, {-50}^{0}$ and ${70}^{0}$ respectively, where one of the states disappear.

\begin{figure}
\includegraphics[scale=0.375]{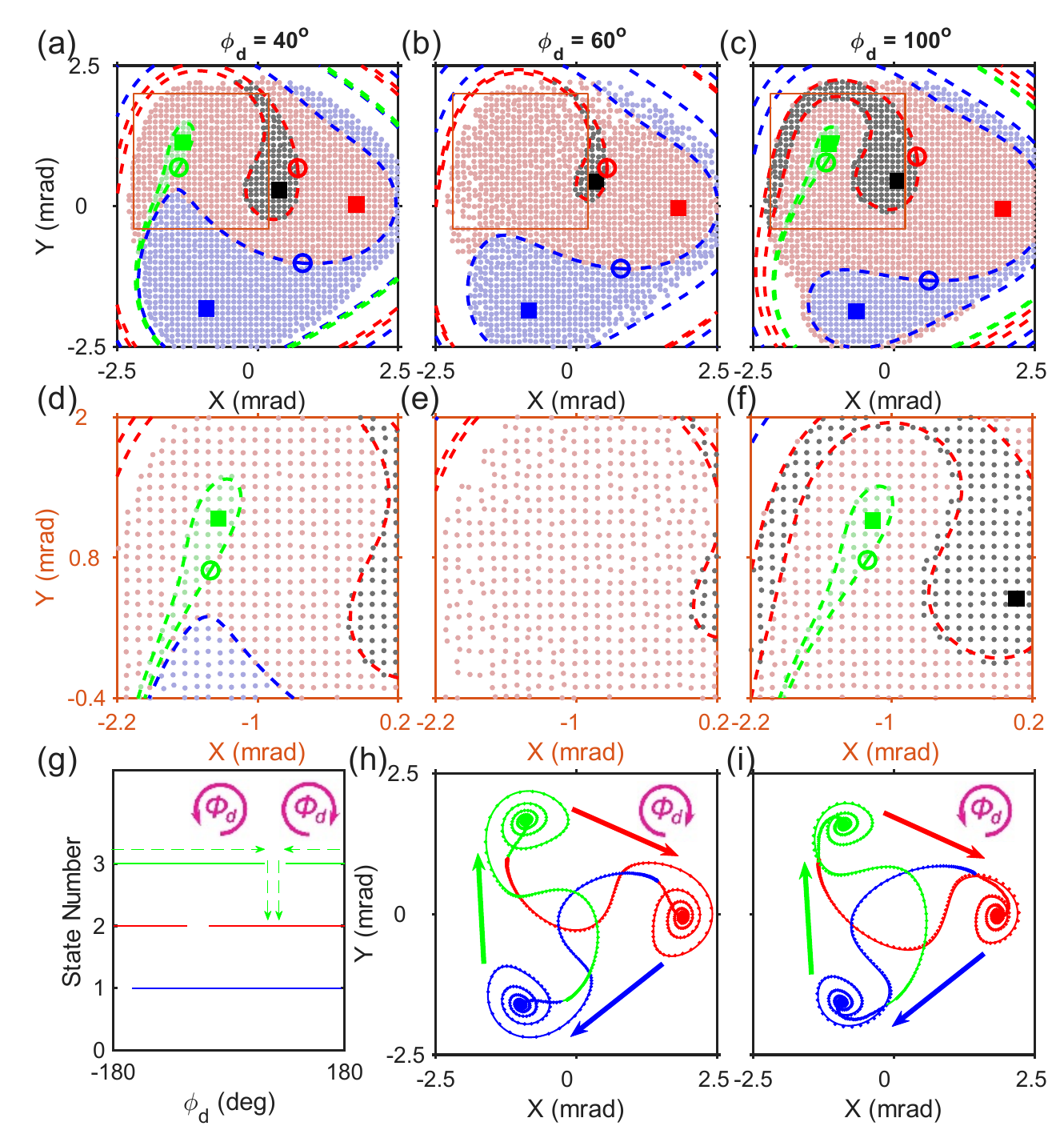}

\caption{(a) At $V_{d}\ = 69.6 \mu$V and ${\phi}_{d} = {40}^{0}$, the green basin is surrounded by the red basin. (b) At ${\phi}_{d} = {60}^{0}$, the green state has merged with the green saddle in a local bifurcation, after which the green basin disappeared. (c) At ${\phi}_{d} = {100}^{0}$, the green basin has re-emerged. The topology is identical to (a). (d), (e), (f) Close up of the regions indicated by the brown squares. (g) The range of ${\phi}_{d}$ at which a state is stable is represented as a solid line. 
The green, red and blue states disappear at the small gap around ${\phi}_{d}=70^{0}$, ${-50}^{0}$ and ${-170}^{0}$ respectively. 
The green state switches to the red state regardless of the direction at which ${\phi}_{d}$ is swept (dashed arrows). (h) When ${\phi}_{d}$ is swept CW in the XY space, sequential interstate switching also occurs CW.
The green state switches to the red state and then the blue state. (i) When ${\phi}_{d}$ is swept CCW, the green state still switches to the red state. Sequential interstate switching occurs CW, opposite to the chirality of ${\phi}_{d}$.
}

\label{fig:Fig3} 
\end{figure}

As long as $V_{d}$ only barely exceeds the threshold and the range of ${\phi}_{d}$ at which a period-tripled state disappears is narrow, no global bifurcations take place in this range of ${\phi}_{d}$. This criterion is satisfied for the data in Fig.~3, so that when the green state disappears, it always lies within the red basin regardless of whether the resonator starts with the basin configuration in Figs.~3(a) or 3(c). 
This seemingly intuitive observation leads to the unexpected behavior that if the resonator is initially in a period-tripled state (e.g.~green), it can only switch to a specific period-tripled state (e.g.~red) and not the other one (e.g.~blue) when the first state disappears with changing ${\phi}_{d}$ [dashed arrows in Fig.~3(g)].

Figure 3(h) shows the transitions between the period-tripled states in the XY phase space when ${\phi}_{d}$ changes linearly in time at a slow rate of ${\varepsilon }_{d}/2\pi$ = -1 mHz. Measurements were done by detuning the symmetry-breaking drive from ${\omega }_{p}$/{3} by ${\varepsilon }_{d}$. The resonator switches between the period-tripled state in the order of green-red-blue in the clockwise (CW) direction as a function of time, with a chirality that is commensurate with that of ${\phi}_{d}$ indicated by the purple arrow. When the direction of sweeping of ${\phi}_{d}$ is reversed by detuning the symmetry-breaking drive from ${\omega }_{p}$/3 by $-{\varepsilon }_{d}$, the order of interstate switching remains unchanged [Fig.~3(i)], i.e. when the green state disappears, the resonator settles into the red state.
The interstate switching is always CW in phase space, independent of whether the symmetry-breaking drive is CW or CCW in the rotating frame. In other words, the response of the resonator rectifies the chirality of the input. 

\textit{Discussion--} The topological and geometric complexity of period-tripled oscillators offers a promising platform to go beyond binary computing and state manipulation. In ordinary period-doubled parametric oscillators, the two states with opposite phases can be identified as a classical bit or an Ising spin\cite{Frimmer2019,Wang2013,McMahon2016,Goto2016,Puri2017,Goto2018,Bello2019,Yamamoto2020,Heugel2019,Alvarez2024,Han2024}. The symmetry-breaking drive plays the role of an external magnetic field, the direction of which is determined by the phase of the drive\cite{Ryvkine2006,Mahboob2010,Kim2010,Han2024}. With three coexisting vibration states, period-tripled oscillators can be used for ternary memory and logic\cite{Jeong2019} as well as representing spin-1 systems\cite{Lorenzo2015}. While earlier demonstrations of period-tripled systems required fined-tuned internal resonance between distinct modes\cite{Svensson2017,Yan2022,Wang2022}, realizing them in a single vibrational mode simplifies device complexity and lowers the technical hurdle for the construction of scalable, coupled resonator arrays. These arrays are analogous to optical and electromechanical Ising machines albeit with spin-1 constituents. In quantum oscillators, interstate switching takes place due to quantum activation\cite{Zhang2017,Zhang2019,Gosner2020}. Coupled quantum period-tripled oscillators have been predicted to settle in a coherent many-body state\cite{Lorch2019}.

While the period-tripled vibrations and topological restructuring of the basins in this paper were measured in an electromechanical resonator, the behaviors are generic and is expected to be observable in other resonators subjected to parametric drive, including superconducting circuits\cite{Siddiqi2004} and trapped particles\cite{Kim2010}, provided that the asymmetry of the confinement potential are modulated near three times the eigenfrequency.

\begin{acknowledgments}
\textit{Acknowledgements--} This work is supported by the Research Grants Council of Hong Kong SAR, China (Project No. 16302022). We acknowledge useful discussions with M. I. Dykman.
\end{acknowledgments}

\textit{Data availability—} The data that support the findings of this article are available from the authors upon reasonable request.


\bibliography{25_period_tripling_topology} 



\appendix

\onecolumngrid
\begin{center}
  \vspace{4.1cm}
  \textbf{\large Supplementary Information}
  \vspace{0.4cm}
\end{center}
\twocolumngrid

\numberwithin{equation}{section} 
\renewcommand{\theequation}{\thesection\arabic{equation}}

\setcounter{secnumdepth}{1}
\renewcommand{\thesection}{\Alph{section}}

\numberwithin{equation}{section}
\renewcommand{\theequation}{\thesection\arabic{equation}}


\textit{Appendix A:  Bifurcation diagram for period-tripled oscillators--} 
The branch of period-tripled oscillations is disconnected from the zero-amplitude branch. Excitation of the period-tripled states requires activation.
Such isolated branches in the response, known as “isola”\cite{Dellwo1982}, have also been observed in other systems including two coupled mechanical modes at 3:1 internal resonance\cite{Yan2022} or for resonators exhibiting negative nonlinear friction\cite{Dong2018,Belardinelli2025}.

\begin{figure}
\includegraphics[scale=0.47]{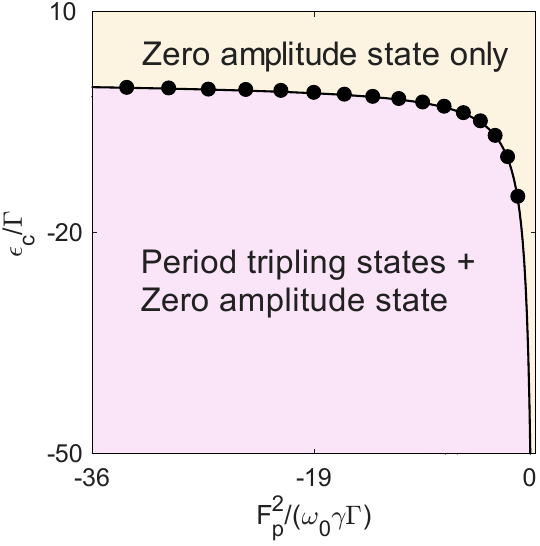}

\caption{Bifurcation diagram for a period-tripled oscillator. The colors yellow and pink correspond to parameter space with zero-amplitude state only and coexistence of three stable period-three states with the stable zero-amplitude state, respectively. The dependence of the scaled bifurcation frequency on the scaled modulation amplitude square is shown as a solid line. Circles are measured results.}

\label{fig:Fig4} 
\end{figure}

Each period-tripled state merges with the corresponding saddle point in a saddle-node bifurcation at:
\setcounter{section}{1} %
\setcounter{equation}{0}
\begin{equation}
    \label{eq:epsilon_c}
 {\epsilon}_{c}\cong \frac{24{\Gamma}^{2}{\omega}_{0}\gamma}{F_{p}^{2}}\ -\ \frac{F_{p}^{2}}{96{\omega}_{0}\gamma},
\end{equation}
where ${\omega}_{p}$ is close to $3{\omega }_{0}$. Figure 4 shows the dependence of ${\epsilon}_{c}$ on $F_p$ as a solid line for negative $\gamma$. Measurements are shown as circles. For $\epsilon > {\epsilon}_{c}$, only the zero-amplitude state is stable. For $\epsilon < {\epsilon}_{c}$, three period-tripled states and the zero-amplitude state coexist. \\

\textit{Appendix B: Excitation and detection scheme--}  The torsional resonator consists of a silicon plate with dimensions of 200 $\mu$m by 200 $\mu$m by 3.5 $\mu$m suspended on its two opposite sides by torsional springs. Each spring measures 40 $\mu$m by 4 $\mu$m by 2 $\mu$m. Two fixed electrodes are located underneath the plate [Fig.~1(c)]. A combination of dc and ac voltages are applied to the left electrode to generate static and periodic electrostatic torque on the plate. Rotations of the plate are detected from the charges that flow out of the top plate as it rotates. In the fundamental mode, the plate undergoes angular oscillations about the torsional springs. The angular displacement from the equilibrium position corresponds to coordinate $\theta$ in Eq.~(1). 

Voltage $V_{\text{total}}$ applied on the left electrode generates electrostatic torque $\tau =\frac{1}{2}\frac{dC}{d\theta }V_{\text{total}}^{2}$ on the top plate, where $C$ is the capacitance between the top plate and the electrode. Expansion of the torque about the initial angle ${\theta }_{0}$ yields
\setcounter{section}{2}
\setcounter{equation}{0}
\begin{equation}
    \label{eq:B1}
 \tau =\frac{1}{2}(C^{\prime }+C^{\prime \prime }\theta +\ \frac{1}{2}C^{\prime \prime \prime }{\theta }^{2}+\frac{1}{6}C^{IV}{\theta}^{3})V_{\text{total}}^{2}			
 \end{equation}
where $C^{\prime }$, $C^{\prime \prime }$, $C^{\prime \prime \prime }$ and $C^{IV}$ are the derivatives of $C$ with respect to rotation angle $\theta$ measured from ${\theta }_{0}$. Terms higher order in $\theta$ are neglected.

$V_{\text{total}}$ contains a dc component and an ac voltage that modulates the asymmetry of the confinement potential:
\begin{equation}
    \label{eq:B2}
	V_{\text{total}}=V_{\text{dc1}}+V_{p}\cos({\omega }_{p}t)			
 \end{equation}			
where ${\omega }_{p} \sim 3{\omega }_{0}$, $V_{p}$ = 95.29 mV and $V_{\text{dc1}}$ = 2 V so that  $V_{p}\ll V_{\text{dc1}}$. 
The modulated torque ${\tau}_{p}=\frac{1}{4}C^{\prime \prime \prime }V_{\text{dc1}}V_{p}{\theta }^{2}\cos({\omega }_{p}t)$ comes from the third term in Eq. (B1).
$F_{p}$ is proportional to $V_{p}$, with proportionality constant $\frac{1}{4}C^{\prime \prime \prime }V_{\text{dc1}}V_{p}/I$, where $I$ is the moment of inertia of the top plate. A symmetry-breaking torque induces topological changes in the basins. It is produced by adding an ac voltage $V_{d}\cos(\frac{{\omega }_{p}}{3}t+{\phi }_{d})$ to $V_{\text{total}}$. The amplitude $F_{d}$ of the symmetry-breaking drive is proportional to $V_{d}$, with proportionality constant  $\frac{1}{2}C^{\prime }V_{\text{dc1}}/I = 4.12\times {10}^{6} \ \text{Nm}^{-1}\text{V}^{-1}\text{kg}^{-1}$. 

In the procedure to measure the basin of attractions, initially $V_{p}$ and $V_{d}$ are set to zero. The dc voltage is modified by $V_{\text{dc2}}$ = 3 mV to shift the eigenfrequency close to $\frac{{\omega }_{p}}{3}$. Furthermore, an ac voltage $V_{\text{init}}\cos[(\frac{{\omega }_{p}}{3})t+{\phi }_{\text{init}}]$ is applied [Fig.~1(d)], which generates a torque $\frac{1}{2}C^{\prime }({V}_{\text{dc1}}+V_{\text{dc2}})V_{\text{init}}\ \cos[\left(\frac{{\omega }_{p}}{3}\right)t+{\phi }_{\text{init}}]$. By choosing $V_{\text{init}}$ and ${\phi }_{\text{init}}$, the resonator is excited to different initial locations of the XY phase space and allowed to settle. At time marked by the dashed line in Fig.~1(d), $V_{\text{dc2}}$ and $V_{\text{init}}$ are both set to zero. Simultaneously, the parametric modulation at ${\omega }_{p}$ is reinstated for measuring the transient response and determining the destination state. \\

\textit{Appendix C: Determination of system parameters--} 
To determine ${\omega }_{0}$ and $\Gamma$, we apply a weak resonant drive only, at frequency $\sim{\omega }_{0}$ without the parametric modulation at ${\omega }_{p}$ (by setting  $V_{p}$ = 0 V) and fit to the linear response of a damped harmonic oscillator. We then increase the amplitude of the resonant drive for the vibrations to enter the nonlinear regime. The Duffing parameter $\gamma$ is determined from the shift of the peak frequency with vibration amplitude. 
The proportionality constant between the parametric modulation $F_{p}$ and $V_{p}$ is determined from the bifurcation diagram (Fig.~4) of period-tripled oscillations. The solid line is a fit of the measured bifurcation frequency ${\epsilon }_{c}$ scaled by $\Gamma$, represented by the solid circles, to the theoretical value given by Eq. (A1) for different values of $F_{p}$. \\

\textit{Appendix D: Calculation of stable states, saddle points and separatrices--} Theoretical analysis is performed in the rotating frame with the substitution $\theta =ue^{i\frac{{\omega }_{p}}{3}t}+u^{\ast }e^{-i\frac{{\omega }_{p}}{3}t}$. $u$ is related to the vibration quadratures $X$ and $Y$ by $u=\frac{1}{2}(X+iY)$. By applying the rotating wave approximation to neglect fast-oscillating terms, the equation of motion (1) can be written as:
\setcounter{section}{4}
\setcounter{equation}{0}
\begin{equation}
    \label{eq:D1}
	\dot{u}+i\epsilon u+\Gamma u-i\frac{9\gamma }{2{\omega }_{p}}{\left|u\right|}^{2}u+i\frac{3F_{p}}{4{\omega }_{p}}{u^{\ast }}^{2}=0		
 \end{equation}			
where the drive detuning frequency $\epsilon =\frac{{\omega }_{p}}{3}-\ {\omega }_{o}$. We set $\dot{u}=0$ to obtain the vibration amplitude and phase for the steady states. The zero-amplitude state with $u = 0$ is found to be stable for all $\epsilon$, as shown by the black line in Fig.~1(b). 
The stable solutions include three coexisting period-tripled states with identical amplitude but phase difference of $2\pi/3$, plotted as the red solid line in Fig.~1(b), whereas the red dashed line represents the amplitude of the unstable solutions corresponding to the three saddle points. 

The separatrices are calculated in the standard way by letting the system evolve backwards in time according to Eq.~(D1), starting at an initial point that is close to the saddle and along the eigenvector with negative eigenvalue in the linearization of Eq.~(D1) about the saddle point. 

When the symmetry breaking drive is applied, a term $\frac{3\ F_{d}}{i4{\omega }_{p}}e^{i{\phi }_{d}}$ is added to the right-hand side of Eq. (D1).\\

\begin{figure}
\includegraphics[scale=0.28]{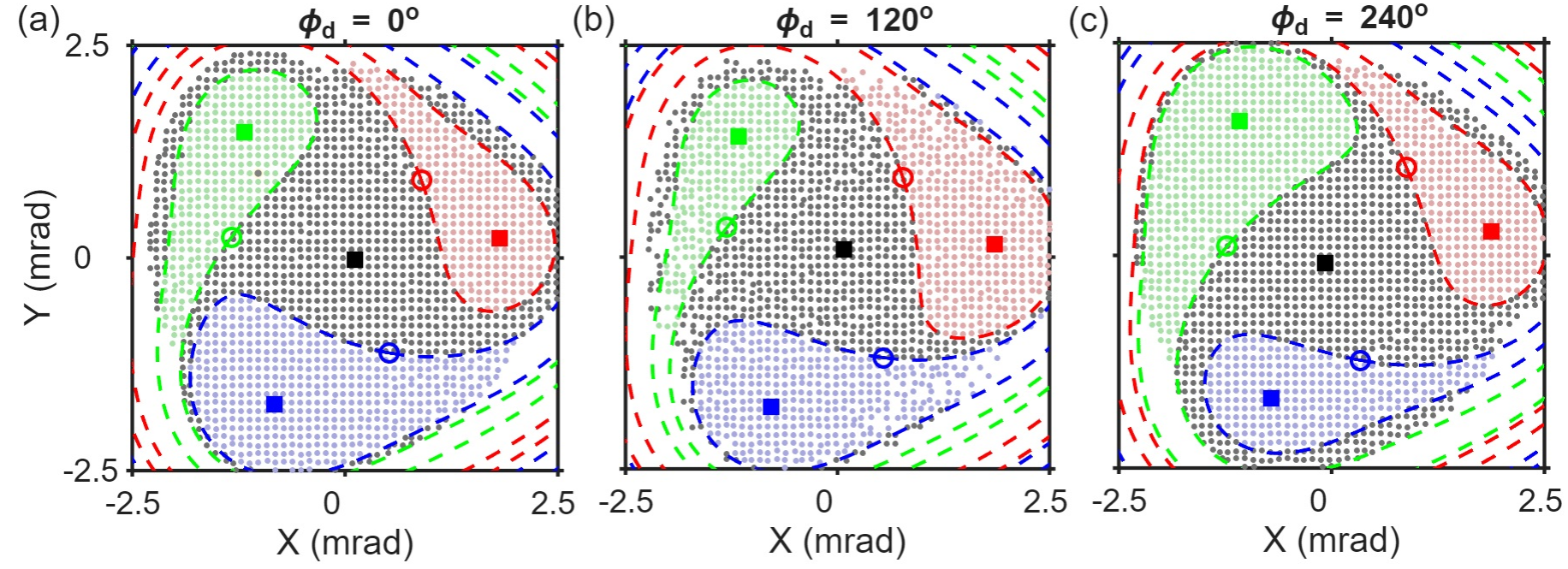}
\caption{At $V_{d}$ = 20 $\mu$V, the blue, red and green basins have expanded relative to $V_{d}$ = 0 V for (a) ${{\phi }_{d}=0}^{0}$, (b) ${{\phi }_{d}=120}^{0}$ and (c) ${{\phi }_{d}=240}^{0}$ respectively with no topological change. Measurements are shown as small circles.}

\label{fig:Fig5} 
\end{figure}

\textit{Appendix E: Basin topology upon increment of ${\phi }_{d}$ by ${120}^{0}$--} A symmetry-breaking drive at $\frac{{\omega }_{p}}{3}$ breaks the three-fold symmetry of the basins. Regardless of the amplitude $V_{d}$ of the symmetry-breaking drive and the complexity of basin topology, when the phase ${\phi}_{d}$ is incremented by ${120}^{0}$, the calculated separatrices and states can be obtained by simply rotating the original results by ${120}^{0}$ and re-assigning the state indices. Figure 5 gives an example for $V_{d}$ = 20 $\mu$V. The largest basins in panels (a), (b) and (c) are blue, red and green respectively. These three basins have the same shape except being rotated by ${120}^{0}$. \\

\begin{figure}
\includegraphics[scale=0.41]{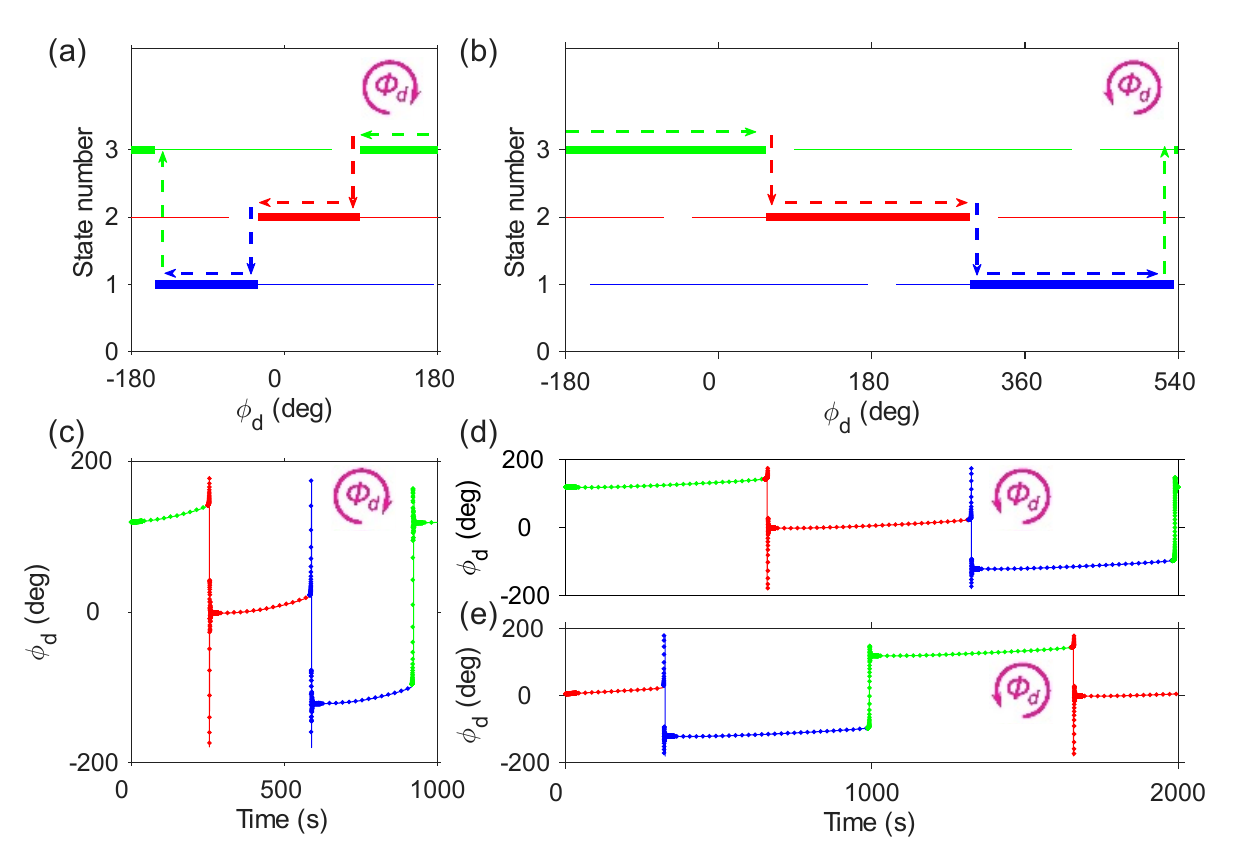}

\caption{(a) The range of ${\phi }_{d}$ at which a state is stable is represented as a solid line. The green, red and blue states disappear at the small gap around ${{\phi }_{d}=70}^{0}$, ${-50}^{0}$  and ${-170}^{0}$ respectively. For CW ${\phi }_{d}$, occupation of the states is represented by the thick lines. The dashed arrows illustrate that interstate switching occurs in ${120}^{0}$ steps. (b) Similar plot when  ${\phi }_{d}$ is swept CCW. Interstate switching occurs in ${240}^{0}$ steps. The step is doubled.  (c) Calculated (lines) and measured (dots) phase of the resonator when ${\phi }_{d}$ is swept CW. (d) (e) Two coexisting responses of the phase when ${\phi }_{d}$ is swept CCW. }
\label{fig:Fig6} 
\end{figure}

\textit{Appendix F: Period doubling in sequential switching—} The gaps in the color lines in Fig.~3(g) indicates the range of ${\phi}_{d}$ for which the corresponding stable states has disappeared for $V_{d}$\ = 69.6 $\mu$V. In Fig.~6(a), successive interstate switching takes place when ${\phi}_{d}$ is decremented by ${120}^{0}$. The period of the resonator response in the $XY$ plane is identical to that of the symmetry-breaking drive. However, when the sign of the frequency detuning of the symmetry-breaking drive is reversed, the time step for interstate switching is doubled and becomes ${240}^{0}$, as shown in Fig.~6(b). The reason is that for a specific period-tripled state, the small gaps on the solid lines in Figs.~6(a) and 6(b) where the state disappears repeat every ${360}^{0}$. On the other hand, between two different period-tripled states, these gaps are shifted in ${\phi}_{d}$ by ${120}^{0}$. In Fig.~6(b), the distance between the gaps of the green state and red state in the positive ${\phi}_{d}$ direction is twice the distance in the negative direction. As a result, in the rotating frame, the period of the response is doubled that of the symmetry-breaking drive if ${\phi}_{d}$ is CCW.

Period-doubling of the response breaks the discrete time-translation symmetry of the detuned symmetry breaking drive in the rotating frame. Interstate switching can occur in two different ways, as depicted in Figs.~6(d) and 6(e). These two responses have the same chirality, but are shifted in time by half of their period. 
Such bistable behavior is reminiscent of ordinary parametric oscillators where the breaking of discrete time translation symmetry leads to two coexisting period-doubled vibrational states that have opposite phases in the laboratory frame.

\end{document}